\documentclass[aps,prd,reprint,amsmath,amssymb,superscriptaddress,floatfix]{revtex4-2}
\usepackage[T1]{fontenc}
\usepackage{lmodern}
\usepackage[utf8]{inputenc}
\usepackage{amsmath,amssymb,bm,graphicx,microtype}
\usepackage[colorlinks=true,linkcolor=blue,citecolor=blue,urlcolor=blue]{hyperref}

\usepackage{xcolor,booktabs}
\ifdefined\CleanRevision
\definecolor{revisioncolor}{rgb}{0,0,0}
\else
\definecolor{revisioncolor}{rgb}{0.8,0,0}
\fi
\DeclareRobustCommand{\rev}[1]{{\color{revisioncolor}#1}}

\newcommand{\R}{\mathbb R}
\newcommand{\vmap}{v_{\mathrm{map}}}
\newcommand{\vCV}{v_{\mathrm{CV}}}
\newcommand{\vinf}{v_{\mathrm{info}}}

\newcommand{\zmode}{\rev{\zeta}}
\begin{document}
\raggedbottom
\title{Non-identifiability of thermal information velocity from Fourier diffusion}
\author{Pengfei Zhu}
\email{pengfei.zhu@bam.de}
\affiliation{Bundesanstalt f\"ur Materialforschung und -pr\"ufung (BAM), 12205 Berlin, Germany}
\author{Julien Lecompagnon}
\affiliation{Bundesanstalt f\"ur Materialforschung und -pr\"ufung (BAM), 12205 Berlin, Germany}
\author{Philipp Daniel Hirsch}
\affiliation{Bundesanstalt f\"ur Materialforschung und -pr\"ufung (BAM), 12205 Berlin, Germany}
\author{Mathias Ziegler}
\affiliation{Bundesanstalt f\"ur Materialforschung und -pr\"ufung (BAM), 12205 Berlin, Germany}
\author{Andreas Mandelis}
\email{andreas.mandelis@utoronto.ca}
\affiliation{Center for Advanced Diffusion-Wave and Photoacoustic Technologies (CADIPT), Department of Mechanical and Industrial Engineering, University of Toronto, Toronto M5S 3G8, Canada}
\affiliation{Institute for Advanced Non-Destructive and Non-Invasive Diagnostic Technologies (IANDIT), Faculty of Applied Science and Engineering, University of Toronto, Toronto M5S 1A4, Canada}
\date{October 27, 2026}
\begin{abstract}
Fourier diffusion determines the leading long-wavelength relaxation of a thermal perturbation but does not determine the causal support of the underlying response. We formulate this as non-identifiability under dynamical reduction: the physical front speed need not be constant among models with the same Fourier diffusivity. Using the classical persistent two-stream process, we exhibit such a family for an explicitly specified local source and temperature observable. Restricting these velocities to the vacuum light speed leaves the non-uniqueness intact. For the Cattaneo--Vernotte realization, we distinguish suppression of the fast relaxation mode from accuracy of the diffusive dispersion and derive a bandwidth- and tolerance-dependent approximation criterion. The established Gaussian diffusion-to-wave identity isolates a different ambiguity: its auxiliary velocity can be rescaled without changing the Fourier field, and integration over unbounded auxiliary time recovers the instantaneous Fourier tails. Finally, bounded kinetic characteristics and spatially local collisions imply a conditional finite propagation bound. Numerical reconstructions and reflective thermography illustrate the dependence of apparent onsets on auxiliary coordinates, regularization, and detection thresholds; they do not measure a microscopic causal front. The distinction is between causal realizability, physical identifiability, and representational freedom, rather than between informative and uninformative thermal measurements in general.
\end{abstract}
\maketitle

\section{Introduction}\label{sec:intro}
The Fourier heat equation assigns a nonzero response at every spatial point immediately after a localized perturbation. Taken as an exact source-to-observable law, it therefore has no finite signal-propagation bound. Taken as a reduced description, it need not determine the causal structure of the microscopic theory from which it emerges. The distinction is central to interpreting diffusion in the presence of a relativistic light cone.

Finite-relaxation constitutive models and kinetic descriptions resolve dynamics absent from Fourier's law. The Cattaneo--Vernotte (CV) model retains heat flux as an independent variable~\cite{Cattaneo1948,Vernotte1958}; modern treatments describe ballistic, hydrodynamic, and non-Fourier transport over a range of scales~\cite{Simoncelli2020,Shiomi2006,Krivtsov2024,Yadav2025,Zeng2026,Qian2025,Shang2022,Xu2023,Crawford2025,RayaMoreno2022}. These developments establish possible dynamical extensions of diffusion, but the existence of an extension does not establish its uniqueness. Our question is the inverse one: can the information-propagation velocity of an underlying model be inferred from its reduced Fourier diffusivity?

The forward ingredients have a long history. Gurtin and Pipkin developed heat conduction with memory and finite wave speeds~\cite{GurtinPipkin1968}. Dunkel and H\"anggi review the telegraph propagator, its singular front weights, its independent diffusion and relaxation parameters, and its diffusion limit in Sec.~5.2, as well as other light-cone-supported diffusive propagators in Sec.~5.3~\cite{DunkelHanggi2009}. Koide gives a microscopic projection-operator derivation of a memory-dependent diffusion equation~\cite{Koide2005}. These results supply the established forward examples on which the following response-identification analysis builds.

The distinction between a signal front and an apparent velocity is familiar in dispersive optics. Phase, group, and pulse-peak velocities do not generally locate the earliest controllable response~\cite{Dorrah2014,Boyd2009,Scalora1995,Japha1996,Amano2015,Wang2003}. Thermal detection times, penetration depths, and reconstructed features likewise depend on the observable and estimation rule~\cite{Burgholzer2022,Kang2026,Thapa2023,Maldague1996,Sun2006,Hedayatrasa2023}. A causal propagation front is instead a boundary of response support. It does not require an oscillatory phase or an experimentally sharp pulse.

Relativistic dissipative theories require attention to causality, stability, and the initial-value problem~\cite{IsraelStewart1979,HiscockLindblom1983}. More recently, an exactly diffusive sector has been embedded in a causal relativistic kinetic theory~\cite{Gavassino2026}, and an exact kinetic interpolation between Fick and Cattaneo dynamics has been constructed~\cite{GavassinoInterpolation2026}. Such results concern realizability and the microscopic meaning of preparation. They do not imply that a diffusion coefficient uniquely determines the support of a response to a local intervention. In particular, a localized density moment need not specify a localized perturbation of all microscopic variables.

The earlier discussion by Kost\"adt and Liu, Herrera and Pav\'on, and the subsequent reply already addressed causal diffusion and the experimental distinction between parabolic and hyperbolic descriptions~\cite{KostadtLiu2000,HerreraPavon2001,KostadtLiu2001}. Our statement does not deny that suitably resolved thermal measurements can distinguish those models. It concerns what follows from the reduced Fourier law itself. Likewise, the virtual-wave literature already treats its mapping speed as an auxiliary choice~\cite{burgholzer2017,burgholzer2025}; our discussion examines the implication for interpreting reconstructed fronts, without attributing a contrary claim to those authors.

Here we compare systems with identical prior histories and a subsequent localized intervention. We first define the relevant response and prove a non-identifiability theorem using an exact two-stream construction. We then quantify the emergence of a Fourier approximation, distinguish auxiliary wave coordinates from physical propagation, and establish a conditional kinetic support bound. The numerical and experimental illustrations address apparent onsets rather than direct measurements of microscopic fronts. Throughout, the material equations are formulated in a homogeneous medium's rest frame. The Minkowski light cone supplies an additional admissibility requirement; we do not claim to construct a complete Lorentz-covariant theory of heat transport.

The contributions are organized around one inference question:
\begin{enumerate}
\item We specify the local source--observable channel and express the loss of front-speed identifiability under the reduction to a common diffusivity, using an exact classical model as a counterexample.
\item We separate a physical constitutive front from the arbitrary speed of an auxiliary wave representation, including the role of unbounded auxiliary-time integration in recovering Fourier tails.
\item We connect these distinctions to the scale and preparation conditions for a Fourier approximation, to an independent kinetic support bound, and to criterion-dependent onsets in thermography.
\end{enumerate}
Together these analyses distinguish information retained by diffusion, supplied by a physical completion, or introduced through an auxiliary coordinate.

\section{Retarded response and causal support}\label{sec:response}
\subsection{The source and observable must be specified}
Let $T$ denote a temperature perturbation and $S$ a local heating rate divided by the constant volumetric heat capacity $C=\rho c_p$. For a linear, translation-invariant model $\mathcal M$ with a specified local source coupling, two histories differing only by $\delta S$ satisfy
\begin{equation}
\delta T(\mathbf r,t)=\int_0^t dt'\int_{\R^d}d\mathbf r'\,
G_{\mathrm R,\mathcal M}(\mathbf r-\mathbf r',t-t')\delta S(\mathbf r',t').
\label{eq:response}
\end{equation}
The response vanishes before the intervention. This temporal nonanticipation alone does not impose finite spatial support. For the specified source--temperature channel, define
\begin{equation}
\begin{split}
\vinf(\mathcal M)&=\inf\{v\geq0:\operatorname{supp}G_{\mathrm R,\mathcal M}\subseteq\mathcal C_v\},\\
\mathcal C_v&=\{(\mathbf r,t):t\geq0,\ |\mathbf r|\leq vt\}.
\end{split}\label{eq:vinfo}
\end{equation}
The infimum is $\infty$ if no finite bound exists; distributional support is included. An extended source generates the union of cones originating at its injection events. Throughout, ``thermal information velocity'' means this ideal, front-defined support velocity: the earliest possible local influence in the specified response channel. It does not mean communication capacity or the velocity of detectable information at a prescribed SNR, as studied in Ref.~\cite{Dorrah2014}. A finite detector threshold defines a separate observable $t_{\mathrm{det}}$, and its absence of a signal does not establish vanishing response support. A channel that does not excite or observe the fastest mode can have a smaller support velocity than the full system. A bound for all local channels requires the complete response matrix or an equivalent domain-of-dependence theorem.

In a relativistically admissible realization, every physical local response must satisfy
\begin{equation}
\operatorname{supp}G_{\mathrm R}\subseteq J^+(0)
=\{(\mathbf r,t):t\geq0,\ |\mathbf r|\leq ct\},
\label{eq:lightcone}
\end{equation}
where $c$ is the vacuum light speed. Inclusion in the future light cone is invariant under proper orthochronous Lorentz transformations. The numerical material speed in Eq.~\eqref{eq:vinfo} is defined in the rest frame. Verifying that a rest-frame model has subluminal characteristics is a necessary consistency test, not by itself a proof of covariant dynamics, stability in other frames, or microscopic realizability.

\subsection{What the Fourier law does and does not determine}
In unbounded space, Fourier diffusion is
\begin{equation}
\partial_tT=\alpha\Delta T+S,\qquad \alpha>0,
\label{eq:heat}
\end{equation}
with retarded Green function
\begin{equation}
G_F(\mathbf r,t)=H(t)(4\pi\alpha t)^{-d/2}
\exp[-|\mathbf r|^2/(4\alpha t)].\label{eq:green}
\end{equation}
For every $t>0$ this kernel is positive at every finite $\mathbf r$, so
\begin{equation}
\vinf(\mathcal F_\alpha)=\infty.\label{eq:fourierinfinite}
\end{equation}
A nonnegative local source difference thus produces a nonzero remote response after injection. Within an exact, noiseless Fourier signal model, its tail is not information-free. Finite sensitivity can conceal that tail but cannot change its mathematical support. Conversely, extrapolating a reduced Fourier law to arbitrarily early and distant events does not establish a superluminal response in a material.

To identify the information discarded by the reduction, consider the linear constitutive relation
\begin{equation}
\mathbf q(\mathbf r,t)=-\int_0^t dt'\int d\mathbf r'\,
K(\mathbf r-\mathbf r',t-t')\nabla T(\mathbf r',t'),
\label{eq:memory}
\end{equation}
together with $C\partial_tT+\nabla\cdot\mathbf q=Q$. Here the initial perturbations and independent flux memory are zero; nonzero prepared fluxes require an additional homogeneous term. Spatial Fourier transformation and one-sided Laplace transformation give
\begin{equation}
D(\mathbf k,s)=Cs+k^2\widetilde K(\mathbf k,s),
\qquad \widetilde T=\widetilde Q/D,\label{eq:denom}
\end{equation}
where $k=|\mathbf k|$ and $s$ is the Laplace variable. If the kernel is regular near $(\mathbf k,s)=(0,0)$ with limit $\kappa>0$, the leading hydrodynamic pole is $s=-\alpha k^2+o(k^2)$, with $\alpha=\kappa/C$. The pole fixes a low-frequency coefficient, not the full transfer function, its other poles, or its large-frequency behavior.

We call an extended constitutive or kinetic model a dynamical completion when it recovers this diffusion law in a stated limit. We call it a finite-speed causal completion only when a finite domain of influence has been demonstrated. Relativistic admissibility imposes the additional requirement~\eqref{eq:lightcone}. Specifying the initial and boundary conditions of the reduced equation does not supply the missing dynamical variables. The dimension $[\alpha]=L^2/T$ already suggests a missing scale; the following construction proves non-identifiability beyond dimensional analysis.

Related restrictions on a reduced stochastic state description appear in the Dudley--Hakim results on nontrivial Lorentz-invariant Markov processes in spacetime under their stated hypotheses~\cite{Dudley1966,Hakim1968,DunkelHanggi2009}. Introducing momentum variables or temporal memory changes those hypotheses. These results motivate care with eliminated variables, but do not replace the source-channel counterexample below.

\section{A constructive non-identifiability theorem}\label{sec:theorem}
\subsection{Exact two-stream realization}
The persistent two-velocity process and its telegraph equation are classical~\cite{Goldstein1951,Kac1974,DunkelHanggi2009}. We use this established construction as a sufficient counterexample to a proposed inference from the reduced law. The proof is retained to make the source coupling, observable, and exact support explicit; it is not a new derivation of persistent-walk dynamics.

\textit{Proposition 1.} For any fixed $\alpha>0$ and any $v>0$, there is a local one-dimensional transport model whose long-wavelength diffusivity is $\alpha$ and whose density-response support velocity is exactly $v$. Consequently, this velocity is not a function of $\alpha$ alone. The conclusion persists if the family is restricted to $0<v\leq c$.

\textit{Proof.} Introduce populations $g_\pm$ moving with velocities $\pm v$ and switching locally at rate $\gamma>0$:
\begin{align}
\partial_tg_++v\partial_xg_+&=-\gamma g_++\gamma g_-+S/2,\label{eq:twostreamplus}\\
\partial_tg_--v\partial_xg_-&=\gamma g_+-\gamma g_-+S/2.\label{eq:twostreamminus}
\end{align}
The symmetric source explicitly fixes the intervention. Normalize the conserved density to temperature units, $T=g_++g_-$, and write $J=v(g_+-g_-)$. Then
\begin{align}
\partial_tT+\partial_xJ&=S,\label{eq:twostreamenergy}\\
\partial_tJ+2\gamma J&=-v^2\partial_xT.\label{eq:twostreammoments}
\end{align}
With $\tau_v=(2\gamma)^{-1}$ and $\alpha=v^2\tau_v$, elimination of $J$ gives
\begin{equation}
\tau_v\partial_t^2T+\partial_tT-\alpha\partial_x^2T
=S+\tau_v\partial_tS.\label{eq:twostreamcv}
\end{equation}
These identities are exact, not a truncation of a higher moment hierarchy.

Free flights and local switching confine an initially supported perturbation in $A$ to $A\oplus[-vt,vt]$. For $S=\delta(x)\delta(t)$ and zero prehistory, the post-impulse populations are $g_\pm(x,0^+)=\delta(x)/2$. Histories without a switch give the nonzero singular contributions
\begin{equation}
G_{\mathrm R}(x,t)\supset
\frac{e^{-\gamma t}}{2}\,[\delta(x-vt)+\delta(x+vt)],\qquad t>0.
\label{eq:ballisticweights}
\end{equation}
Here $\supset$ denotes contributions to the distribution, with a nonnegative interior remainder. The support reaches both cone boundaries, proving $\vinf=v$ for this channel.

Choose $\gamma_v=v^2/(2\alpha)$. The source-free eigenvalues are
\begin{equation}
\lambda_\pm(k)=\frac{-1\pm\sqrt{1-4\alpha\tau_vk^2}}{2\tau_v},
\label{eq:roots}
\end{equation}
and the slow branch satisfies
\begin{equation}
\lambda_+(k)=-\alpha k^2-\alpha^2\tau_vk^4+O(k^6).
\label{eq:slowexpansion}
\end{equation}
Every member therefore has the same leading diffusivity. Two distinct positive values of $v$, including two values below $c$, give distinct exact support velocities. This proves the proposition.\hfill$\square$

The theorem establishes non-identifiability over a model class; it does not assert that every member can describe the same particular material. Further microscopic constraints may select a smaller family. Even after imposing the rest-frame light-cone inequality, however,
\begin{equation}
0<v\leq c,\qquad \tau_v=\frac{\alpha}{v^2}\geq\frac{\alpha}{c^2}
\label{eq:relativisticrestriction}
\end{equation}
leaves a continuum of candidates. This restriction is necessary for relativistic admissibility of this family and is not a covariant kinetic construction.

To state the inverse content precisely, let $\mathcal D(\mathcal M)=\alpha$ denote the leading diffusivity of a completion and let $\mathcal V(\mathcal M)=\vinf(\mathcal M)$ for the fixed channel. Identifiability from $\alpha$ would require
\begin{equation}
 \mathcal D(\mathcal M_1)=\mathcal D(\mathcal M_2)
 \ \Longrightarrow\ 
 \mathcal V(\mathcal M_1)=\mathcal V(\mathcal M_2),
 \label{eq:fibercriterion}
\end{equation}
or, equivalently, a single-valued function $F$ with $\mathcal V=F\circ\mathcal D$ on the chosen model class. Proposition~1 violates this requirement even among subluminal members. It is enough to provide two members of the stated model class with different speeds; no claim that these exhaust possible microscopic models is needed.

For fixed source and initial data, those candidates have the same \emph{reduced} Fourier prediction $T_F[\alpha]$. Consequently, no deterministic processing of that prediction alone can assign the correct physical speed uniformly to every member of the family. This remains true if the reduced Fourier field is supplied exactly and its inverse problem is solved without noise. The statement does not identify the finite-scale temperature responses of the different completions with one another. Structural loss under model reduction and numerical instability in reversing diffusion are separate issues.

\subsection{The constitutive scale and its independent measurement}
For the isotropic CV equations in $d$ dimensions,
\begin{equation}
\begin{aligned}
C\partial_tT+\nabla\cdot\mathbf q&=Q,\\
\tau_q\partial_t\mathbf q+\mathbf q&=-\kappa\nabla T,
\end{aligned}\label{eq:cvfirst}
\end{equation}
the memory kernel has $\widetilde K=\kappa/(1+\tau_qs)$. For zero prehistory the temperature transfer function is
\begin{equation}
\frac{\widetilde T}{\widetilde S}
=\frac{1+\tau_qs}{\tau_qs^2+s+\alpha k^2},\qquad \alpha=\kappa/C.
\label{eq:cvtransfer}
\end{equation}
The numerator matters: a source applied to the first-order conservation law does not give the same Green function as an arbitrary forcing of the second-order telegraph equation. Equivalently,
\begin{equation}
\tau_q\partial_t^2T+\partial_tT-\alpha\Delta T
=S+\tau_q\partial_tS.\label{eq:telegraph}
\end{equation}

The source-derivative term is the standard consequence of eliminating a relaxing flux from the energy balance and fixes the retarded intervention consistently~\cite{DunkelHanggi2009}.
For initial-value calculations, $T_0$ and $\mathbf q_0$ determine $\partial_tT(0)=S(0)-C^{-1}\nabla\cdot\mathbf q_0$. They cannot be replaced by unrelated temperature and time-derivative data without changing the preparation.

With $\mathbf J=\mathbf q/C$ and no source, the positive quadratic energy density and its flux obey
\begin{equation}
\begin{aligned}
e&=\tfrac12T^2+\frac{\tau_q}{2\alpha}|\mathbf J|^2,\\
\partial_te+\nabla\cdot(T\mathbf J)&=-\frac{|\mathbf J|^2}{\alpha},\\
|T\mathbf J\cdot\mathbf n|&\leq\sqrt{\alpha/\tau_q}\,e.
\end{aligned}\label{eq:energy}
\end{equation}
For compactly supported data, the exterior-cone energy estimate therefore gives a finite domain of dependence with characteristic bound
\begin{equation}
\vCV=\sqrt{\alpha/\tau_q}.\label{eq:cvvelocity}
\end{equation}
Equation~\eqref{eq:energy} is a stability estimate for this linear rest-frame system, not an assertion of a relativistic entropy law. Damping decreases the energy inside the cone but does not change its characteristics. CV thermal responses have also been studied in laser-flash geometries~\cite{Tang1999}.

The many-to-one reduction is $(v,\tau_v)\mapsto\alpha=v^2\tau_v$. A measurement resolving $\tau_q$, or another independent coefficient such as the $k^4$ term in Eq.~\eqref{eq:slowexpansion} within this model, can remove the ambiguity. Thus the theorem concerns the reduced Fourier law, even when known exactly. It does not imply that exact finite-bandwidth responses of different completions coincide or that all thermal measurements are intrinsically uninformative about relaxation.

This distinction also limits any statement about speed bounds. Once a constitutive class and extra temporal or spatial response coefficients are independently constrained, thermal data may identify parameters or provide bounds within that class. Such conclusions use more information than the single coefficient $\alpha$ and do not contradict Proposition~1. The article therefore makes no universal claim that every thermal measurement can supply only a lower speed bound, or that no thermal experiment could determine an upper bound under justified additional assumptions.

\section{When is the Fourier approximation valid?}\label{sec:crossover}
\subsection{Spectral separation and preparation}
The longitudinal temperature--flux block of the CV generator has the eigenvalues~\eqref{eq:roots}, with $\tau_v$ replaced by $\tau_q$. They coalesce at
\begin{equation}
k_c=\frac{1}{2\sqrt{\alpha\tau_q}}.\label{eq:kc}
\end{equation}
At $k=k_c$ the block is defective; this exceptional point separates overdamped and underdamped modes~\cite{ZhuHeat2026}. It is a wavenumber threshold, not a universal instant separating non-Fourier and Fourier transport. At the exceptional point, a Jordan contribution proportional to $t e^{-t/(2\tau_q)}$ replaces the decomposition into two distinct exponential modes.

For $0\leq k<k_c$, write a source-free mode after preparation as
\begin{equation}
\widehat T(k,t)=A_+(k)e^{\lambda_+(k)t}+A_-(k)e^{\lambda_-(k)t}.
\label{eq:modal}
\end{equation}
Its gap and fast-to-slow amplitude ratio are
\begin{equation}
g(k)=\lambda_+-\lambda_-=
\frac{\sqrt{1-4\alpha\tau_qk^2}}{\tau_q},\qquad
r(k)=\left|\frac{A_-}{A_+}\right|.\label{eq:gap}
\end{equation}
For $A_+\ne0$, suppression of the fast term relative to the slow term to tolerance $\varepsilon_f>0$ requires
\begin{equation}
t\geq t_f(k)=\frac{[\ln(r(k)/\varepsilon_f)]_+}{g(k)},
\label{eq:tfast}
\end{equation}
where $[a]_+=\max(a,0)$ and $t_f=0$ if $r=0$. Near $k_c$, the gap vanishes and this diagonal-mode estimate ceases to be uniform. If $A_+=0$, no surviving diffusive amplitude is available for this relative comparison.

\subsection{A bandwidth- and tolerance-dependent criterion}
Suppression of the fast branch is necessary for a slow-mode description but is insufficient for the Fourier approximation. Define the positive slow-dispersion correction
\begin{equation}
\begin{aligned}
\delta(k)&=-\lambda_+(k)-\alpha k^2\\
&=\frac{[1-\sqrt{1-4\alpha\tau_qk^2}]^2}{4\tau_q}
=\alpha^2\tau_qk^4+O(k^6).
\end{aligned}\label{eq:delta}
\end{equation}
Comparison with the projected Fourier mode
$\widehat T_F^{(+)}=A_+e^{-\alpha k^2t}$ gives the explicit bound
\begin{equation}
\begin{aligned}
\frac{|\widehat T-\widehat T_F^{(+)}|}{|A_+|e^{-\alpha k^2t}}
&\leq 1-e^{-\delta(k)t}\\
&\quad+r(k)e^{-[g(k)+\delta(k)]t}\\
&\leq\delta(k)t+r(k)e^{-g(k)t}.
\end{aligned}
\label{eq:modeerror}
\end{equation}
The two terms measure dispersion error and residual fast-mode contamination, respectively. They have different time dependence.

For a retained band $k\leq k_b<k_c$, suppose $r(k)\leq R$ on the excited modes. Set $g_{\min}=g(k_b)$ and $\delta_{\max}=\delta(k_b)$. A sufficient uniform relative modal criterion is
\begin{equation}
\frac{[\ln(R/\varepsilon_f)]_+}{g_{\min}}
\leq t\leq\frac{\varepsilon_d}{\delta_{\max}},
\label{eq:window}
\end{equation}
which guarantees error at most $\varepsilon_f+\varepsilon_d$. The upper bound is omitted when $\delta_{\max}=0$. If the interval is empty, the selected bandwidth, preparation, and tolerances do not support this approximation. The reference uses the slow-mode projection $A_+$; comparison with a Fourier solution initialized by the full $\widehat T_0=A_++A_-$ additionally incurs the initial-slip term $|A_-|/|A_+|$ in this normalization. Appendix~\ref{app:spectral} gives the amplitudes explicitly.

Equation~\eqref{eq:window} is a sufficient CV criterion for a stated error norm, not a universal transition time for matter. At fixed nonzero $k$, a small dispersion mismatch accumulates in relative error at very long times even though both amplitudes decay. Absolute-error or detector-weighted criteria may behave differently. In the hydrodynamic scaling $\alpha k^2t=O(1)$ and $\alpha\tau_qk^2\ll1$, the dispersion error remains small while the fast transient is suppressed. Beyond CV, the corresponding analysis requires the actual nonhydrodynamic spectrum and preparation amplitudes.

The classical zero-relaxation limit~\cite{DunkelHanggi2009}, $\tau_q\to0^+$ at fixed $\alpha$, $k$, and $t>0$, also recovers diffusion after an initial layer. However, Eq.~\eqref{eq:cvvelocity} then diverges. At fixed finite $c$, this limiting sequence eventually violates Eq.~\eqref{eq:relativisticrestriction}; it cannot remain a family of subluminal physical completions. A relativistically compatible diffusion approximation is instead taken at long wavelengths and resolved times within a fixed admissible model. Neither limit permits the approximate Fourier tail to determine the exact microscopic front.

\section{An auxiliary wave is not a causal completion}\label{sec:wave}
\subsection{Exact representation and rescaling}
Virtual-wave methods represent diffusive data using auxiliary wave fields for imaging and inversion~\cite{burgholzer2025,burgholzer2017}. Their utility does not identify an auxiliary wave speed with a material propagation velocity.

The arbitrariness of the virtual speed is already part of that concept. We retain the representation because it addresses a specific inverse question: whether introducing and reconstructing an auxiliary finite front supplies the physical velocity absent from the Fourier reduction. The distinction below concerns the physical interpretation of a reconstructed onset. Let $f\in C_c^\infty(\R^d)$ be the initial temperature and $A=-\Delta\geq0$. The Fourier solution is $T(t)=e^{-\alpha tA}f$, defined by spectral calculus. In spatial Fourier space this multiplies $\widehat f(\mathbf k)$ by $e^{-\alpha k^2t}$; an operator Taylor series is not needed and need not converge for arbitrary smooth data.

For any prescribed $\vmap>0$, define
\begin{equation}
\begin{aligned}
\partial_u^2U_v&=\vmap^2\Delta U_v,\\
U_v(\mathbf r,0)&=f(\mathbf r),\qquad \partial_uU_v(\mathbf r,0)=0.
\end{aligned}\label{eq:wave}
\end{equation}
The established Weierstrass (Gaussian heat--cosine) identity is
\begin{equation}
\begin{aligned}
T(\mathbf r,t)&=\int_0^\infty K_v(t,u)U_v(\mathbf r,u)\,du,\\
K_v(t,u)&=\frac{\vmap}{\sqrt{\pi\alpha t}}
\exp[-\vmap^2u^2/(4\alpha t)],\qquad t>0.
\end{aligned}\label{eq:subordination}
\end{equation}
Its proof is given in Appendix~\ref{app:gaussian}. This is a heat-semigroup/cosine-family relation~\cite{Gregosiewicz2025,bobrowski2014}, not an analytic continuation of a measured dispersion relation or a physical travel-time distribution. The auxiliary field may change sign. For a one-dimensional heat kernel, $K_v(t,u)=2\vmap G_F(\vmap u,t)$ for $u\geq0$, but Eq.~\eqref{eq:subordination} integrates over auxiliary time rather than physical space.

Setting $\ell=\vmap u$ eliminates the mapping speed:
\begin{equation}
T(t)=\int_0^\infty\frac{e^{-\ell^2/(4\alpha t)}}{\sqrt{\pi\alpha t}}
\cos(\ell\sqrt A)f\,d\ell.\label{eq:scale}
\end{equation}
Thus $U_{v_2}(\mathbf r,u)=U_{v_1}(\mathbf r,v_2u/v_1)$, although both representations produce the same Fourier history. This exact coordinate freedom is distinct from the physical non-identifiability of Sec.~\ref{sec:theorem}. The latter compares different dynamics sharing a leading diffusion law; Eq.~\eqref{eq:scale} compares different representations of one and the same diffusion solution.

\begin{figure*}[t]
		\centering
		\includegraphics[width=\textwidth]{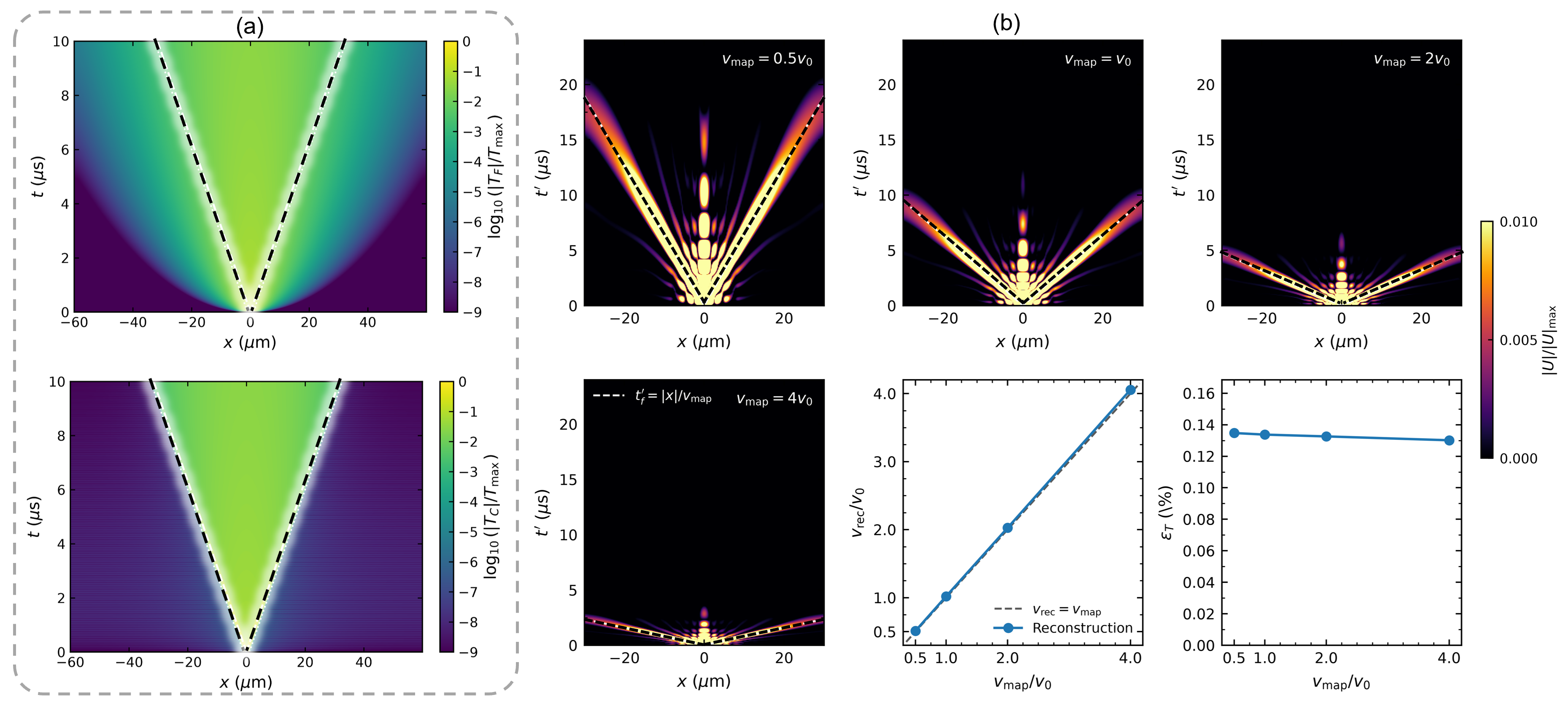}
		\caption{Rescaling an auxiliary wave representation of diffusion. (a) Fourier temperature field $T_F$ (upper) and the finite-front comparison field $T_C$ (lower), shown as normalized logarithmic amplitudes in position $x$ and physical time $t$. The white guide lines illustrate a reference cone; the Fourier field has no exact support boundary along them. (b) From left to right, auxiliary fields in position $x$ and auxiliary time $t'$ reconstructed with $v_{\mathrm{map}}=0.5v_0$, $v_0$, $2v_0$, and $4v_0$, where $v_0$ is the reference speed used in the plot. Black dashed lines indicate $t'_f=|x|/v_{\mathrm{map}}$. The final two plots compare fitted and prescribed speeds and display the plotted reconstruction error $\varepsilon_T$. Rescaling the auxiliary time changes the displayed wave slope without measuring the physical front of the Fourier field.}\label{fig1}
	\end{figure*}

If $f$ is supported in $A_0$, the auxiliary wave vanishes whenever $\operatorname{dist}(\mathbf r,A_0)>\vmap u$. Nevertheless, $K_v(t,u)>0$ for all $u>0$. The integral includes arbitrarily large auxiliary propagation distances at each physical $t>0$, so it supplies no finite physical support cutoff. For nonzero nonnegative $f$, positivity of the heat kernel guarantees a nonzero Fourier field at every finite distance. This explains how finite-domain auxiliary waves reconstruct an infinite-support heat field without equating $u$ with physical propagation time.

For a physical source, Duhamel's principle gives
\begin{equation}
T(t)=e^{-\alpha tA}f+\int_0^t e^{-\alpha(t-\sigma)A}S(\sigma)\,d\sigma.
\label{eq:duhamelheat}
\end{equation}
The identity applies to each injection time $\sigma$ separately. It does not imply that an arbitrary finite-window temperature trace uniquely determines a physical wave. For suitable boundary conditions the spectral identity extends to nonnegative self-adjoint spatial operators. A geometric propagation bound for the auxiliary wave requires, separately, a local wave operator and compatible local boundary conditions. A stationary thermal offset can be subtracted when it is independently known; an unknown slowly varying experimental baseline is not automatically a stationary solution.

\subsection{Reconstruction and identifiability}
Forward heat evolution attenuates a spatial eigenmode by $e^{-\alpha k^2t}$. Inversion at positive time amplifies its noise by $e^{\alpha k^2t}$; finite-window trace inversion also requires regularization. A regularized inverse may have a reproducible onset, but the onset belongs to an estimator, its prior, and its chosen coordinate scale. Prescribing $\vmap$ and recovering a slope near $\vmap$ tests consistency of that representation. Even choosing $\vmap=\vCV$ does not equate the undamped wave equation~\eqref{eq:wave} with the damped, source-coupled CV response~\eqref{eq:cvtransfer}.

The special-relativistic light cone cannot calibrate an auxiliary coordinate. It constrains physical responses in $(\mathbf r,t)$, whereas $u$ in Eq.~\eqref{eq:subordination} is an integration variable with no independently established physical clock. Recovering a temperature history accurately therefore neither identifies a constitutive relaxation time nor verifies a material causal front.

The logical separation is exact: Proposition~1 compares different physical evolutions with a common reduced coefficient; Eq.~\eqref{eq:scale} compares different coordinate representations of one reduced evolution. An inverse representation cannot select a physical completion merely by introducing a freely rescalable coordinate. This is the role of Sec.~\ref{sec:wave} in the argument, rather than a claim to introduce a new heat--wave transform or a new reconstruction algorithm.

\section{A conditional kinetic propagation bound}\label{sec:kinetic}

The following is a standard bounded-characteristic domain-of-dependence argument, included to identify the microscopic assumptions that provide an upper bound independently of $\alpha$. Its role is complementary to the non-identifiability result: a carrier-speed constraint is extra physical information, rather than a quantity supplied by Fourier diffusion.
For mode-resolved deviations $g_{\zmode}$ from a homogeneous equilibrium, consider
\begin{equation}
\partial_tg_{\zmode}+\mathbf v_{\zmode}\cdot\nabla g_{\zmode}
=\mathcal C_{\zmode}[g]+s_{\zmode}.\label{eq:bte}
\end{equation}
For phonons, $\zmode=(\mathbf p,\nu)$ labels crystal wave vector $\mathbf p$ and branch $\nu$, and $\mathbf v_{\zmode}=\nabla_{\mathbf p}\omega_{\zmode}$. The crystal wave vector is distinct from the macroscopic temperature wave vector $\mathbf k$. The group velocity here is the streaming characteristic of the adopted kinetic model; the bound below follows from that transport equation, not from a general identification of group velocity with signal velocity.

Assume uniformly bounded velocities $|\mathbf v_{\zmode}|\leq v_{\max}$, collisions local in space, $\mathcal C[0]=0$, and a well-posed mild evolution whose local-in-space collision map is locally Lipschitz in a suitable mode norm. Sources and initial perturbations are localized, and the measured temperature is a local, convergent moment of $g$. These assumptions exclude instantaneous nonlocal coupling and unbounded streaming speeds. For continuum mode spaces they must hold in the norm used to construct the solution.

Along $\mathbf r_{\zmode}(\sigma)=\mathbf r-\mathbf v_{\zmode}(t-\sigma)$,
\begin{equation}
\begin{split}
g_{\zmode}(\mathbf r,t)={}&g_{\zmode,0}(\mathbf r-\mathbf v_{\zmode} t)\\
&+\int_0^t[\mathcal C_{\zmode}[g]+s_{\zmode}]
(\mathbf r_{\zmode}(\sigma),\sigma)\,d\sigma.
\end{split}\label{eq:char}
\end{equation}
Every free-flight segment advances by at most its duration times $v_{\max}$, and a local collision cannot create support at a remote point. If $A_0$ is the union of the initial mode supports, Picard iteration yields
\begin{equation}
\begin{split}
\operatorname{supp}g(t)\subseteq{}&(A_0\oplus B_{v_{\max}t})\\
&\cup\bigcup_{0\leq\sigma\leq t}
[\operatorname{supp}s(\sigma)\oplus B_{v_{\max}(t-\sigma)}],
\end{split}\label{eq:kineticsourcecone}
\end{equation}
where $B_r$ is a ball of radius $r$. Appendix~\ref{app:kinetic} supplies the proof. Local moments inherit this inclusion; cancellations can shrink their support but cannot enlarge it. Thus for the selected temperature response,
\begin{equation}
\vinf\leq v_{\max}.\label{eq:kineticcone}
\end{equation}
Equality requires source and observable coupling to modes that reach the outer boundary; it is not implied by the upper-bound proof. For nonlinear comparisons about a nonzero common history, locality and a uniqueness estimate for the difference evolution replace the zero-background argument.

If the microscopic realization also obeys the relativistic light-cone constraint, the hierarchy is
\begin{equation}
\vinf\leq v_{\max}\leq c.\label{eq:hierarchy}
\end{equation}
Finite propagation has also been established in relativistic Boltzmann theory~\cite{Lin2020}. Equation~\eqref{eq:hierarchy} is conditional on the stated kinetic hypotheses; it is not derived from $\alpha$ and does not convert a phonon approximation into a fundamental relativistic theory. Additional interactions must be included when assessing the full physical response.

As already emphasized by van Kampen and reviewed by Dunkel and H\"anggi, a telegraph or moment approximation can fail near a parent model's front~\cite{vanKampen1970,DunkelHanggi2009}. A moment closure can reproduce a kinetic model's low-frequency behavior while misrepresenting its support. For example, an isotropic single-speed relaxation approximation may give $\alpha=v_g^2\tau_q/3$, hence $\vCV=v_g/\sqrt3$. This is a closure characteristic, not generally the exact kinetic front. Rare unscattered carriers can retain support out to $v_gt$ even when their amplitude is exponentially small. Agreement with diffusion, or even a sub-carrier CV characteristic, therefore does not establish equality of support between a closure and its parent kinetic dynamics. Conversely, a closure whose characteristic exceeds the parent bound cannot reproduce its exact causal response.

\begin{figure*}[t]
		\centering
		\includegraphics[width=\textwidth]{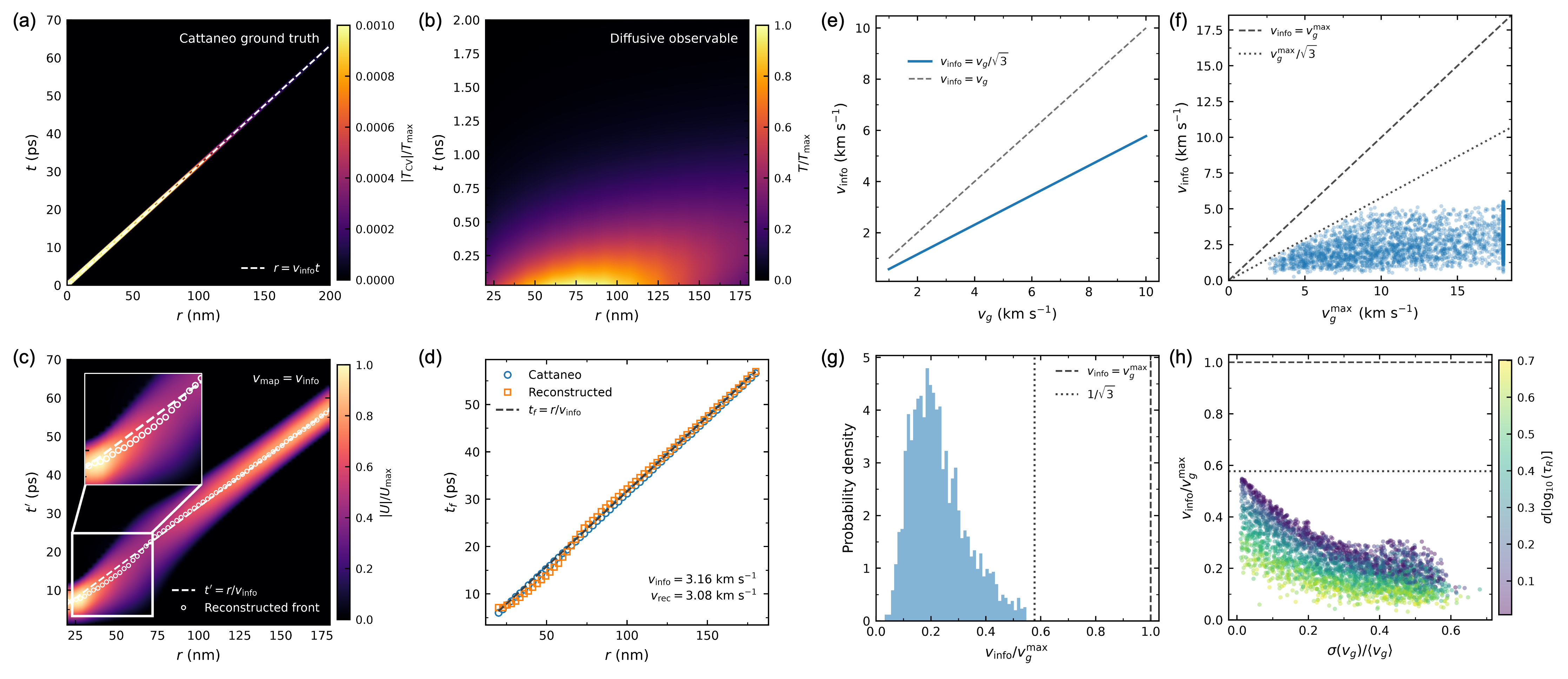}
		\caption{Physical, diffusive, and auxiliary fronts in an illustrative model comparison. (a) Cattaneo--Vernotte (CV) temperature response in distance $r$ and physical time $t$, with the dashed model characteristic $r=v_{\mathrm{info}}t$. (b) Fourier temperature response over a different time range; its nonzero tail does not define a sharp front. (c) Reconstructed auxiliary field versus $r$ and auxiliary time $t'$ after choosing $v_{\mathrm{map}}=v_{\mathrm{info}}$; circles mark the reconstructed onset and the dashed line denotes $t'=r/v_{\mathrm{info}}$. (d) Onset times extracted from the CV and auxiliary displays compared with the prescribed straight line. (e) Illustrative single-speed relations $v_g/\sqrt{3}$ and $v_g$ under the stated moment-closure assumptions. (f) Sampled effective speeds versus maximum carrier speed; dashed and dotted lines denote $v_g^{\max}$ and $v_g^{\max}/\sqrt{3}$. (g) Distribution of sampled speed ratios $v_{\mathrm{info}}/v_g^{\max}$. Panel (d) annotates the prescribed speed $3.16$ and fitted speed $3.08\,\mathrm{km\,s^{-1}}$. (h) Sampled ratios versus normalized carrier-speed spread $\sigma(v_g)/\langle v_g\rangle$.}\label{fig2}
	\end{figure*}

An exact diffusive sector of a kinetic theory~\cite{Gavassino2026,GavassinoInterpolation2026} need not consist of arbitrary locally prepared microscopic states. Restricting a kinetic evolution to such a sector and independently prescribing a local source for a scalar diffusion equation are different operations. Our results concern the latter response-identification question and do not exclude exact diffusive sectors under their specified preparation constraints.

\section{Numerical and experimental illustrations}\label{sec:illustrations}
\subsection{Auxiliary slopes, model fronts, and inverse sensitivity}
Figure~\ref{fig1} compares the Fourier field $T_F=e^{-\alpha tA}f$, a finite-front comparison field $T_C$, and auxiliary reconstructions with four prescribed mapping speeds. The Fourier logarithmic contours are amplitude levels, not support boundaries. Changing $\vmap$ changes the reconstructed slope while retaining the same Fourier input. The plotted reconstruction error tests forward agreement; it does not measure the error in an independently known material velocity.

Figure~\ref{fig2}(a--d) contrasts a prescribed CV front with a Fourier observable and an auxiliary reconstruction calibrated to the chosen CV speed. The printed values $3.16$ and $3.08\,\mathrm{km\,s^{-1}}$ differ by approximately $2.53\%$; this is an arithmetic comparison of the displayed values, not an independently verified estimator uncertainty. The different time ranges in panels (a)--(c) must not be read as pointwise views of one physical evolution. Panels (e)--(h) concern an assigned effective closure speed, denoted $v_{\mathrm{eff}}$ in the interpretation here. The printed symbol $v_{\mathrm{info}}$ in those panels is not the support velocity defined in Eq.~\eqref{eq:vinfo}. These panels do not establish a kinetic-front distribution. In particular, the line $v_g/\sqrt3$ has only the moment-closure meaning discussed in Sec.~\ref{sec:kinetic}.

\begin{figure*}[t]
		\centering
		\includegraphics[width=\textwidth]{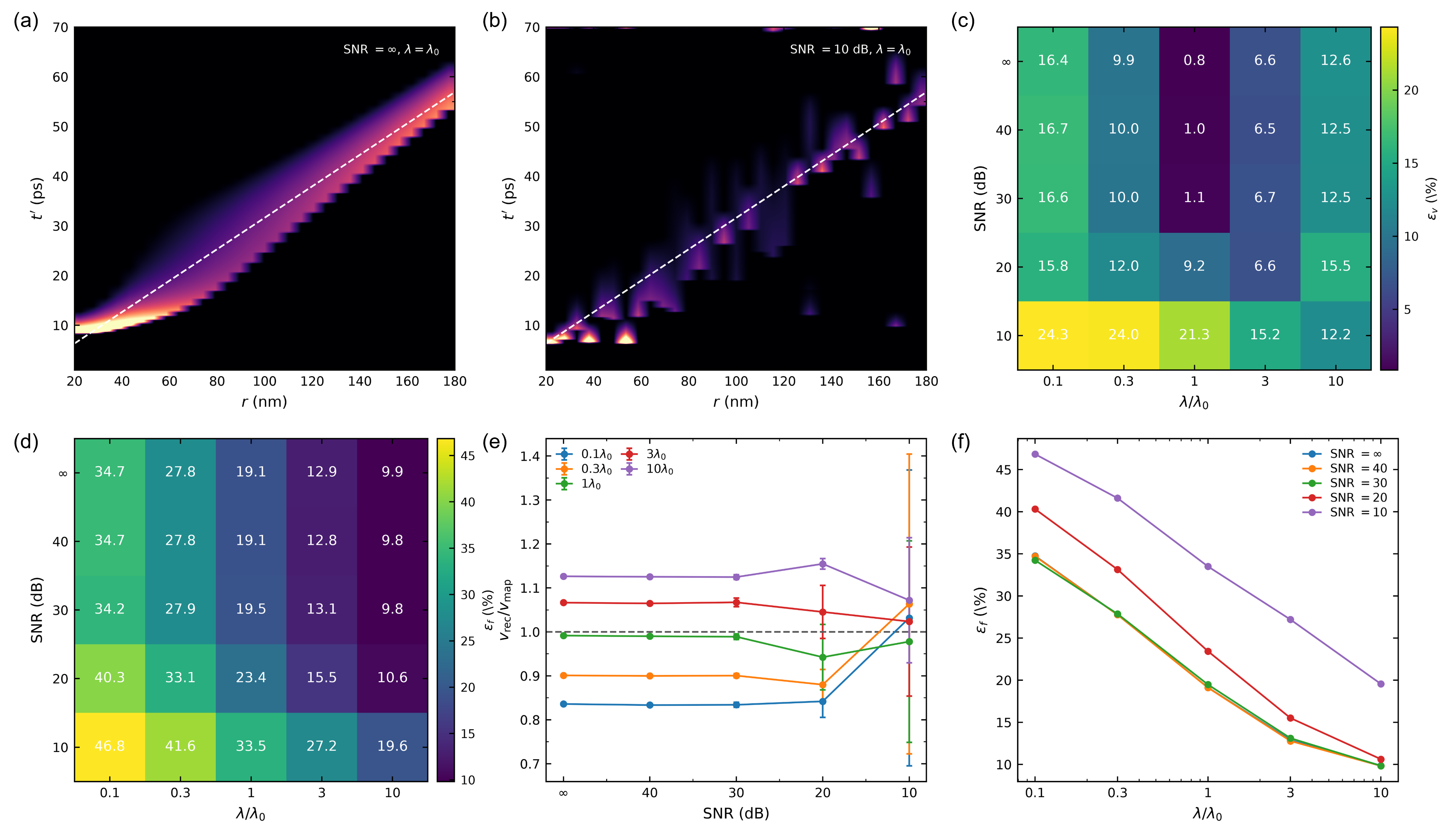}
		\caption{Sensitivity of the reconstructed auxiliary onset to noise and regularization. (a) Reconstructed field in distance $r$ and auxiliary time $t'$ with noise-free data and baseline regularization $\lambda=\lambda_0$. (b) Corresponding reconstruction at $10\,\mathrm{dB}$ signal-to-noise ratio (SNR), with the same $\lambda$. White dashed lines in (a) and (b) show the prescribed auxiliary onset $t'=r/v_{\mathrm{map}}$. (c) Plotted velocity error $\varepsilon_v$ (percent) across SNR and $\lambda/\lambda_0$. (d) Plotted onset error $\varepsilon_f$ (percent) for the same parameter grid. (e) Ratio of fitted to prescribed speed, $v_{\mathrm{rec}}/v_{\mathrm{map}}$, versus SNR at several regularization strengths; the dashed line denotes equality. (f) Onset error versus $\lambda/\lambda_0$ at the indicated SNRs. These reconstructed features depend on the inversion settings and do not certify an exact physical response front.}\label{fig3}
	\end{figure*}

Figure~\ref{fig3} compares inverse results at different signal-to-noise ratios and regularization ratios. Noise-free data do not remove regularization bias. The plotted $0.8\%$ velocity discrepancy at the displayed baseline setting cannot be directly compared with the $2.53\%$ difference in Fig.~\ref{fig2}(d) without a common definition of onset, fitting interval, and inverse settings. Likewise, the crossing of a displayed speed ratio through unity is not a physical calibration criterion. The displayed velocity and onset errors respond differently to regularization, so improving a fitted slope need not improve a reconstructed onset.

\subsection{Reflective thermography and detection times}
\begin{figure*}[t]
		\centering
		\includegraphics[width=\textwidth]{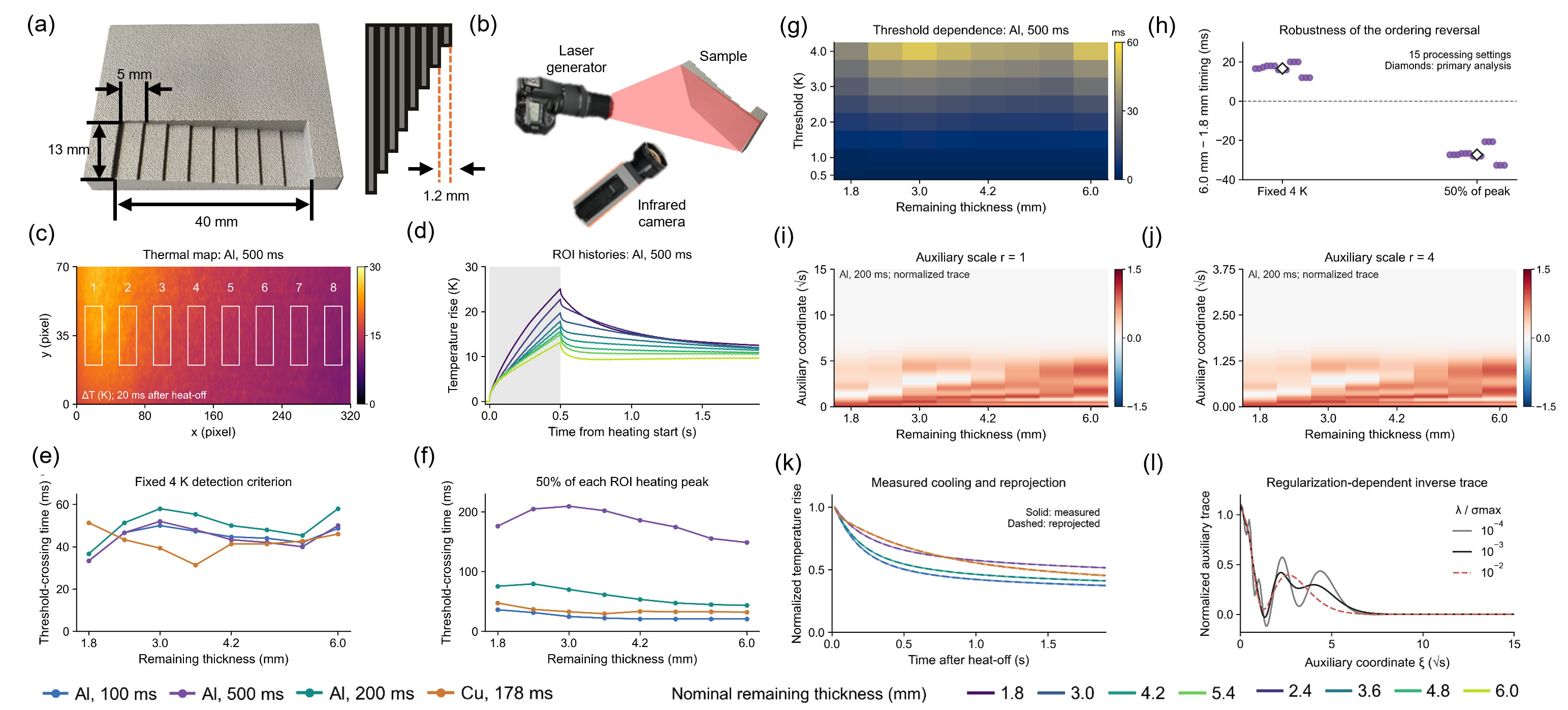}
		\caption{Detection-criterion dependence and auxiliary representations of reflective thermography. (a) Sample (Aluminum). (b) Experimental setup. (c) Baseline-subtracted aluminum temperature map 20 ms after a 500 ms heating pulse. Boxes mark eight nominal thickness ROIs, ordered from 1.8 to 6.0 mm. (d) Corresponding ROI temperature histories; shading indicates heating. The experimental cooling traces retain a nonzero baseline offset over the observation window; a true long-time steady state is not established. (e,f) Detection times across all four acquisitions using a fixed 4 K threshold (e) or 50\% of each ROI's heating peak (f). (g) Threshold-dependent detection times in the 500 ms aluminum acquisition. (h) Difference between 6.0 and 1.8 mm detection times under 15 combinations of ROI and baseline definitions. Diamonds mark the primary analysis; the reversal persists across processing settings. (i,j) The same normalized auxiliary trace field from the 200 ms aluminum acquisition displayed at prescribed coordinate-scale ratios of 1 and 4. This is an auxiliary coordinate, not measured propagation depth or arrival time. (k) Measured (solid) and reprojected (dashed) normalized cooling curves for the 1.8 mm ROI in each acquisition. Normalization uses the temperature rise 20 ms after heating ends. (l) Regularization dependence of the 1.8 mm aluminum trace under the 200 ms pulse. Color bars show temperature rise in K (c), detection time in ms (g) and normalized trace amplitude (i,j). Sampling was 1500 Hz.}\label{fig4}
	\end{figure*}

In the reflective experiment, optical heating and infrared detection occur at the same specimen surface [Fig.~\ref{fig4}(a,b)]. Grooved aluminum and copper specimens provide eight regions of interest (ROIs) with nominal remaining thicknesses from $1.8$ to $6.0\,\mathrm{mm}$ in $0.6\,\mathrm{mm}$ increments. The four acquisitions use $100$, $200$, and $500\,\mathrm{ms}$ heating for aluminum and $178\,\mathrm{ms}$ for copper. Temperature histories are sampled at $1500\,\mathrm{Hz}$, averaged within each ROI, and referenced to the preheating baseline. Detection requires three consecutive samples above either $4\,\mathrm K$ or $50\%$ of that ROI's heating peak. The rule is stated mathematically in Appendix~\ref{app:observables}.

The measurement is used as a controlled comparison of onset definitions applied to the same thermal history, not to establish a non-Fourier departure. A reversal that is compatible with ordinary Fourier slab conduction is directly relevant to this purpose: threshold order alone does not define a material propagation front. It is not claimed as a new conduction mechanism.

The aluminum map $20\,\mathrm{ms}$ after the $500\,\mathrm{ms}$ pulse and the corresponding traces show a thickness-dependent amplitude [Fig.~\ref{fig4}(c,d)]. The same traces give opposite detection orderings for the two criteria. In the primary analysis, the $6.0\,\mathrm{mm}$ ROI crosses $4\,\mathrm K$ approximately $17\,\mathrm{ms}$ later than the $1.8\,\mathrm{mm}$ ROI, but reaches its own half-peak approximately $27\,\mathrm{ms}$ earlier. These are approximate readings of plotted markers, not statistical confidence intervals. The reversal persists across the 15 ROI/baseline settings in panel (h); such processing variants are sensitivity checks on one acquisition, not independent replicates.

The fixed threshold compares equal temperature rises; the half-peak threshold compares different absolute rises and uses the completed heating history. It is therefore a retrospective feature measure. Remaining thickness in this reflective geometry is not a source--receiver separation. Dividing it by a threshold-crossing time does not measure a through-thickness information velocity. The observation establishes criterion dependence, not microscopic superluminality or a violation of any finite-speed model.

The cooling traces remain above their initial baseline during the observation window. They may reflect redistribution within the specimen and heat exchange with its surroundings; the data do not establish a true steady state. Relaxation toward a Fourier constitutive regime is distinct from return to ambient temperature. The offset therefore does not contradict a diffusive limit, but its physical origin requires longer recordings or independent boundary characterization.

Figure~\ref{fig4}(i)--(l) illustrates a separate inverse ambiguity. Changing the auxiliary scale from $r=1$ to $r=4$ compresses the displayed coordinate range by four while preserving the represented trace. Here the printed $r$ is a dimensionless scale label only; we denote that scale by $a$ in Appendix~\ref{app:observables}, reserving spatial $r$ for distance. The ordinate $\xi$ has units $\sqrt{\mathrm s}$; Appendix~\ref{app:observables} gives its normalization. Reprojected curves remain close to measured cooling curves while the inverse traces change with regularization. These pointwise time-trace fits do not establish a spatially resolved response to a local intervention.

\subsection{What an independent propagation measurement requires}
Resolving competing completions requires local excitation, known source--detector separations, characterized source and detector response functions, and access to times and lengths at which the predictions differ. Ultrafast thermoreflectance provides constraints on short-time processes~\cite{paddock1986,miklos1989,li2025,zhu2010}, but measured optical responses can also involve electron--phonon exchange and thermoelastic effects. Those processes cannot in general be assigned a single CV relaxation time. Adding a relaxation process to an otherwise parabolic model does not automatically provide finite support.

An apparent diffusivity fitted across different time windows and spatial scales can test convergence toward a common diffusion law. The criterion in Sec.~\ref{sec:crossover} explains why that convergence depends on the unresolved spectrum and preparation. An exact support claim remains stronger: failure to detect a signal supplies a sensitivity-dependent amplitude bound, not a proof that the retarded response vanishes identically. The present thermography resolves neither a microscopic relaxation time nor a material support front.

For a specified CV model, the resolved slow-branch departure is controlled by
\begin{equation}
 \varepsilon_{\tau}(k)=\alpha\tau_q k^2,
 \label{eq:resolvedscale}
\end{equation}
along with preparation amplitudes and the observation window. A numerical exclusion of $\tau_q$ or $\vinf$ would require the effective wavenumber band, a calibrated forward response, and experimental uncertainty. None is inferred solely from remaining thickness or camera sampling. We therefore assign no quantitative microscopic speed exclusion to Fig.~\ref{fig4}. That limitation concerns its use as a propagation measurement; it does not invalidate its within-record comparison of detector thresholds, or the model-class counterexample established independently in Sec.~\ref{sec:theorem}.

\section{Conclusions}\label{sec:conclusion}
The main result is a limitation of inference from a reduced thermal law: the front-defined information velocity of the underlying response is not fixed by its Fourier diffusivity. An exact two-stream family proves this statement for a specified local source and density observable: different switching rates and streaming velocities have the same leading diffusion coefficient but distinct response supports. A subluminal restriction narrows the admissible family without making the reduction injective. Higher-order dispersion or independent relaxation measurements can distinguish members; the theorem does not assert equality of their complete finite-scale responses.

For CV dynamics, a quantitative separation of fast-mode decay and slow-dispersion error gives a preparation-, bandwidth-, and tolerance-dependent Fourier approximation. The exceptional point does not define a universal crossover time, and the formal zero-relaxation limit at fixed diffusivity cannot remain subluminal. The auxiliary heat--wave identity makes a different ambiguity explicit: its mapping velocity is an arbitrary coordinate scale, and unbounded auxiliary-time integration restores the Fourier tails. It supplies no physical causal completion.

Bounded kinetic characteristics and local collisions provide a conditional domain-of-dependence theorem, inherited by local temperature moments. Relativistic admissibility further requires containment within the Minkowski light cone. Numerical reconstructions and reflective thermography demonstrate why fitted slopes and detection thresholds cannot replace these dynamical constraints. Fourier's instantaneous tail is an exact property of the reduced equation; interpreting it as a material signal requires information that the reduction has discarded. Establishing a material-specific propagation velocity therefore requires an independently justified response model and measurements capable of distinguishing its unresolved dynamics.

\begin{acknowledgments}
This work was supported by the Adolf Martens Fellowship (Grant No. BAM-AMF-2025-1). A. Mandelis acknowledges the Natural Sciences and Engineering Research Council (NSERC) Discovery Grants Program (RGPIN-2026-07599) and the CFI-JELF program (No. 38794).
\end{acknowledgments}

\section*{Data Availability}
My manuscript has no associated data.

\section*{Conflict of interest}
The authors declare that they have no conflict of interest.

\section*{Author contribution}
P.Z. derived the theory and analyzed the data; J.L., P.D.H. performed the experiments; M.Z. and A.M. reviewed the manuscript.

% AUTHOR ACTION: insert an accurate data-availability statement after confirming
% the repository/access route for the underlying measurements and simulation code.

\appendix
\section{Spectral amplitudes and the diffusion approximation}\label{app:spectral}
For the homogeneous CV equation, let $\widehat T_0(k)$ and $\widehat T_1(k)$ denote the initial temperature and its time derivative, the latter fixed by the flux preparation. Away from the exceptional point,
\begin{equation}
\begin{aligned}
A_+&=\frac{\widehat T_1-\lambda_-\widehat T_0}{\lambda_+-\lambda_-},\\
A_-&=\frac{\lambda_+\widehat T_0-\widehat T_1}{\lambda_+-\lambda_-}.
\end{aligned}\label{eq:amplitudes}
\end{equation}
Thus the diffusivity does not determine the fast-mode contamination: the initial flux matters. For zero initial flux and no source, $\widehat T_1=0$ and, at small $k$, $A_-=O(\alpha\tau_q k^2)\widehat T_0$ and $A_+=\widehat T_0-A_-$. The symmetric two-stream impulse has exactly this preparation after injection.

Using $\lambda_+=-\alpha k^2-\delta$ and $\lambda_-=-\alpha k^2-\delta-g$, Eq.~\eqref{eq:modal} becomes
\begin{equation}
\frac{\widehat T}{A_+e^{-\alpha k^2t}}
=e^{-\delta t}+\frac{A_-}{A_+}e^{-(\delta+g)t}.
\end{equation}
The triangle inequality and $1-e^{-x}\leq x$ for $x\geq0$ prove Eq.~\eqref{eq:modeerror}. A uniform modal bound also yields a relative $L^2$ bound for the retained band by Parseval's identity, with the projected Fourier field in the denominator. It does not imply a pointwise relative bound at spatial zeros produced by modal interference.

For fixed $k$ and suitably bounded compatible preparations, $\tau_q\to0^+$ suppresses the fast branch for fixed $t>0$, while $\lambda_+\to-\alpha k^2$. This convergence is not uniform in unbounded $k$, in the initial layer, or in front-resolving scalings. Support is not preserved by the singular limit: each positive-$\tau_q$ system has a finite cone, whereas the limiting Fourier Green function has global spatial support. Section~\ref{sec:crossover} explains why this formal limit differs from a diffusion approximation within the subluminal family.

\section{Gaussian heat--cosine identity}\label{app:gaussian}
For $f\in C_c^\infty(\R^d)$, spatial Fourier transformation gives
\begin{equation}
\widehat T(\mathbf k,t)=e^{-\alpha k^2t}\widehat f(\mathbf k),\qquad
\widehat U_v(\mathbf k,u)=\cos(\vmap ku)\widehat f(\mathbf k).
\label{B1}
\end{equation}
The elementary transform
\begin{equation}
\int_0^\infty e^{-au^2}\cos(bu)\,du
=\frac12\sqrt{\frac\pi a}\,e^{-b^2/(4a)},\qquad a>0,
\end{equation}
with $a=\vmap^2/(4\alpha t)$ and $b=\vmap k$, yields
\begin{equation}
\int_0^\infty\frac{\vmap e^{-\vmap^2u^2/(4\alpha t)}}{\sqrt{\pi\alpha t}}
\cos(\vmap ku)\,du=e^{-\alpha k^2t}.\label{B4}
\end{equation}
Fourier inversion proves Eq.~\eqref{eq:subordination}. The kernel integrates to one on $u\geq0$. For a nonnegative self-adjoint operator $A$, the bounded cosine family and the normalized integrable kernel extend the identity to $L^2$ by spectral calculus. No contour deformation or unspecified normalization factor is required. Positivity of the Gaussian weight does not make the generally sign-changing wave field a probability density of physical travel times.

The shared spatial spectral basis of diffusion and Schr\"odinger evolution is another mathematical correspondence, sometimes useful in thermal-wave descriptions~\cite{Mandelis1985}. For a common nonnegative spatial operator, diffusion weights an eigenmode by a real decaying exponential while unitary evolution weights it by a phase. This shared basis does not equate the observables, preparations, or causal response of the two theories and is not used in the non-identifiability proof.

\section{Support preservation for local kinetic collisions}\label{app:kinetic}
For clarity first set $s=0$. Define the streaming semigroup
$\mathsf S_{\zmode}(t)h(\mathbf r)=h(\mathbf r-\mathbf v_{\zmode} t)$ and start Picard iteration from free streaming. Then
\begin{equation}
g^{(n+1)}_{\zmode}(t)=\mathsf S_{\zmode}(t)g_{\zmode,0}
+\int_0^t\mathsf S_{\zmode}(t-\sigma)\mathcal C_{\zmode}[g^{(n)}(\sigma)]\,d\sigma.
\label{eq:picard}
\end{equation}
The support denotes the union over modes. Locality and $\mathcal C[0]=0$ imply $\operatorname{supp}\mathcal C[g]\subseteq\operatorname{supp}g$. Bounded streaming gives
\begin{equation}
\operatorname{supp}\mathsf S_{\zmode}(t)h
\subseteq\operatorname{supp}h\oplus B_{v_{\max}t}.
\end{equation}
If $\operatorname{supp}g^{(n)}(\sigma)\subseteq A_0\oplus B_{v_{\max}\sigma}$, streaming its collision term over $t-\sigma$ gives support in
\begin{equation}
A_0\oplus B_{v_{\max}\sigma}\oplus B_{v_{\max}(t-\sigma)}
=A_0\oplus B_{v_{\max}t}.
\end{equation}
Induction proves the inclusion for every iterate. Convergence in the stated mild-solution norm, hence distributionally, preserves vanishing outside this closed cone. The source term adds the union of injection cones in Eq.~\eqref{eq:kineticsourcecone}. This proof gives an upper bound only; the no-switching contributions in Eq.~\eqref{eq:ballisticweights} are the extra ingredient establishing equality for the two-stream model.

\section{Experimental observables and auxiliary normalization}\label{app:observables}
Let $\Delta T_i(t_n)$ be the baseline-subtracted ROI temperature, with $t_n$ measured from heat-on. The crossing rule is
\begin{equation}
\begin{split}
t_{\mathrm{det},i}(\theta_i)=\min\{t_n\geq0:\;&\Delta T_i(t_{n+j})\geq\theta_i,\\
&j=0,1,2\},
\end{split}
\end{equation}
when a crossing exists. Here $\theta_i=4\,\mathrm K$ or $P_i/2$, and $P_i$ is that ROI's peak during heating. At $1500\,\mathrm{Hz}$, consecutive samples are separated by $0.667\,\mathrm{ms}$ and three qualifying samples span $1.33\,\mathrm{ms}$. This is not the complete timing uncertainty, which also depends on triggering, exposure, noise, and source rise time. Cooling times are referenced to heat-off; the displayed cooling curves are normalized by the temperature rise $20\,\mathrm{ms}$ after heat-off.

In Eq.~\eqref{eq:subordination}, define $\xi=\vmap u/\sqrt\alpha$, with $[\xi]=\sqrt{\mathrm s}$. Then
\begin{equation}
\begin{aligned}
T(\mathbf r,t)&=\int_0^\infty\frac{e^{-\xi^2/(4t)}}{\sqrt{\pi t}}V(\mathbf r,\xi)\,d\xi,\\
V(\mathbf r,\xi)&=U_v(\mathbf r,\sqrt\alpha\xi/\vmap).
\end{aligned}
\end{equation}
For a dimensionless $a>0$, changing variables gives
\begin{equation}
\begin{aligned}
T(\mathbf r,t)&=\int_0^\infty\frac{a e^{-a^2\xi^2/(4t)}}{\sqrt{\pi t}}
V_a(\mathbf r,\xi)\,d\xi,\\
V_a(\mathbf r,\xi)&=V(\mathbf r,a\xi).
\end{aligned}
\end{equation}
Coordinate compression therefore preserves the represented history without assigning a speed to a material signal. The identity specifies a normalization freedom, not unique recovery of an ideal wave from finite-window experimental traces.

\end{document}